\documentclass[lettersize,journal]{IEEEtran}
\usepackage{amsmath,amsfonts}
\usepackage{amssymb}
\usepackage{url}
\usepackage{tabularx}
\newcolumntype{Y}{>{\centering\arraybackslash}X}
\usepackage{enumitem}
\usepackage[skip=0pt]{caption}
\usepackage{setspace}
\usepackage{multirow}
\usepackage{booktabs}
\usepackage{bbm}
\RequirePackage{subcaption}
\usepackage{algorithmicx}
\usepackage[ruled,vlined,linesnumbered]{algorithm2e}
\algnewcommand\algorithmicinput{\textbf{Input:}}
\algnewcommand\algorithmicoutput{\textbf{Output:}}
\usepackage{tcolorbox}
\usepackage{listings}
\usepackage{xcolor}
\usepackage{graphicx}
\usepackage{textcomp}
\usepackage{xcolor}
\usepackage{hyperref}
\usepackage{fvextra}
\usepackage{color}
\usepackage{tcolorbox}
\usepackage{listings}
\usepackage[dvipsnames]{xcolor}
\usepackage{algpseudocode}
\newtcolorbox{myalgorithm}[2][]{%
  colback=white,
  colframe=darkgray!80,
  fonttitle=\bfseries,
  title=#2,
  boxrule=0.4pt,
  arc=2pt,
  left=1mm, right=1mm, top=1mm, bottom=1mm,
  #1
}

\begin{document}

\title{Forge-LLM: A Self-Remediating Harness for Log Data Preparation}

\author{Chengyu~Song,
        Jianming~Zheng,% <-this % stops a space
\thanks{Chengyu Song and Jianming Zheng are with the Department of Systems Engineering Institute, Academy of Military Sciences, Beijing, China (e-mail: songchengyu@alumni.nudt.edu.cn; jianmingzheng@nudt.edu.cn).}}% <-this % stops a space



\maketitle

\begin{abstract}
Data preparation for log-driven systems is notoriously challenging: logs are heterogeneous, rapidly evolving, and distributed across multiple independent systems with fragmented semantics.
Existing pipeline-based and LLM-driven approaches rely on rigid workflows or shallow prompt-based synthesis, which fail to provide robust, entity-consistent, and adaptive log processing in dynamic environments.
While LLM-based automation is a natural direction, its direct application to log preparation faces three key obstacles: brittleness under system evolution, lack of cross-source entity grounding, and absence of runtime corrective adaptation during execution.
In this work, we propose Forge-LLM, the first entity-centric LLM-powered data preparation harness for log systems.
Forge-LLM embeds LLMs into a full-loop execution infrastructure that supports intent-driven pipeline construction, entity-grounded cross-source log synthesis, and runtime self-stabilizing execution.
It further introduces a comprehensive operator library for reusable log transformations and an entity-centered synthesis mechanism that aligns heterogeneous logs around persistent entities such as users, hosts, and processes.
During execution, Forge-LLM continuously monitors intermediate states and adaptively corrects inconsistencies to ensure robust data preparation under system dynamics.
On LogPub, CERT, and LANL, Forge-LLM ranks first on all preparation-quality metrics (PIS/ES/OE), and its prepared data retain up to 100\% of expert-crafted preprocessing performance on downstream anomaly and security detection tasks.
It preserves entity grounding quality under identity uncertainty (NMI $\geq$ 87\%, Purity up to 92.5\%) even without direct user IDs, and its self-stabilization restores execution success from 10\% to 82--94\% and output equivalence from 8\% to 81--96\% after injected perturbations.
\end{abstract}


\section{Introduction}
\IEEEPARstart{D}{ata} preparation remains a major bottleneck in data science workflows, often dominating the cost of end-to-end analysis~\cite{DBLP:books/wi/DasuJ03}, particularly for log data with heterogeneous sources and fragmented semantics. 
In the era of Large Language Models (LLMs)~\cite{DBLP:journals/corr/abs-2303-08774,DBLP:conf/nips/Ouyang0JAWMZASR22}, this challenge is further amplified, as scaling laws highlight the central role of data quantity and quality in determining model performance~\cite{DBLP:journals/corr/abs-2203-15556,DBLP:conf/nips/SorscherGSGM22}. 
Consequently, the ability to curate high-quality log data has emerged as a key limiting factor for downstream system intelligence, directly affecting downstream task performance such as anomaly detection~\cite{DBLP:conf/ccs/Du0ZS17} and root-cause analysis~\cite{11229645}.

While log data has been extensively studied in system monitoring and security, its preparation remains largely ad hoc, with limited automation and reliance on scripts or loosely structured workflows~\cite{DBLP:conf/icws/HeZZL17}.
To improve reusability, pipeline-based methods~\cite{DBLP:journals/vldb/AliW17,DBLP:journals/corr/abs-2308-10828,DBLP:journals/tse/ZhangXLZLGZZ26} organize preprocessing logic into predefined pipelines, introducing a higher-level abstraction over ad hoc scripts. 
This higher-level abstraction significantly reduces manual effort and improves the reusability of log data preparation workflows.

\begin{figure}[t]
	\centerline{\includegraphics[width=0.94\columnwidth]{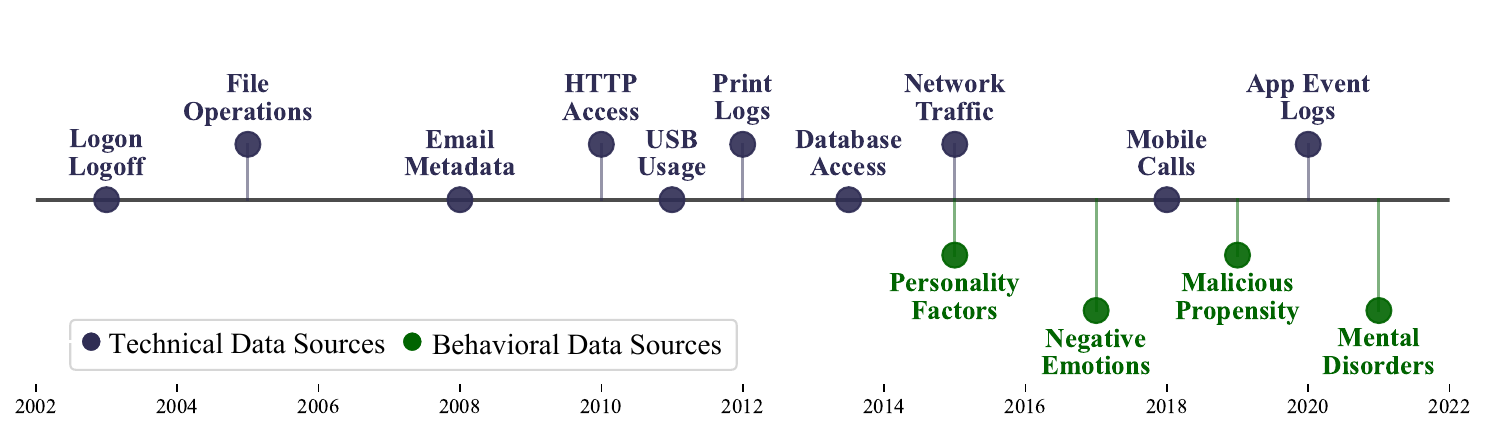}}
	\caption{Growth of available data sources over time.}  
	\label{timeline}
    \vspace{-1.5em}
\end{figure}

\vspace{0.5em}
\noindent \textbf{\textit{Motivation}}.
Despite their effectiveness in improving automation and reusability, existing pipeline-based methods have become increasingly difficult to adapt under rapidly evolving information systems.
As modern systems continuously introduce more diverse data sources, schemas, and behavioral signals across both technical and operational dimensions~\cite{gheyas2016detection} (see Fig.~\ref{timeline}), existing approaches struggle to operate reliably over heterogeneous and evolving log environments.
This limitation largely stems from their reliance on predefined execution assumptions, where workflows are constructed around fixed processing logic and expected data characteristics that may no longer hold as systems evolve.
This observation naturally raises a more fundamental question: \textit{how can log data preparation support flexible and adaptive execution over evolving heterogeneous log environments?}

\vspace{0.5em}
\noindent \textbf{\textit{Challenges}}
A seemingly natural remedy is to leverage recent LLM-driven data preparation frameworks, such as DataFlow~\cite{DBLP:journals/corr/abs-2512-16676} and Data-Juicer~\cite{DBLP:conf/sigmod/Chen0MCPGGXLGLD24}, which treat operators as the basic orchestration unit to enable more flexible pipeline construction under diverse queries and contexts~\cite{DBLP:journals/tse/CroftXB23}.
While promising for adaptive pipeline construction, these frameworks remain insufficient for capturing the key characteristics of log data. 
Unlike conventional data types, log data is tightly coupled with evolving systems and distributed across heterogeneous sources. 
For example, reconstructing a user session requires linking authentication, email, and network logs from different systems, which existing LLM-based data preparation frameworks struggle to model jointly.
This implies that log data preparation is not merely an isolated file transformation, but a semantic reconstruction over entity-linked event streams.
 
Overall, we formalize the challenge of building a flexible and entity-centric log data preparation framework as follows:
\begin{enumerate}[leftmargin=*,nosep,label=\arabic*.]
    \item \textbf{Explicit structural assumptions vs. Implicit log semantics.}
     Existing data preparation frameworks rely on generic record-level operators under the assumption that data structures are explicit and stable. However, log data exhibits implicit structure and distributed semantics, where meaningful behaviors are often scattered across heterogeneous event streams. 
     
    \item \textbf{Process-centric pipelines vs. Entity-grounded behavioral continuity.}
     Current data preparation frameworks organize pipeline execution around transformation states passed through sequential steps. However, log semantics are centered on persistent entities such as users and hosts, whose behaviors evolve across heterogeneous event streams. Without entity-grounded state tracking, pipelines cannot maintain cross-source behavioral continuity.
    
    \item \textbf{Post-hoc failure diagnosis vs. Cascading error propagation}
     Recent LLM-based data preparation systems perform post-hoc analysis after pipeline failures. However, log pipelines are sequential and tightly coupled, where early errors propagate through downstream stages. This is amplified in log processing due to dependencies on prior parsing and entity alignment.
\end{enumerate}

\begin{figure}[t]
	\centerline{\includegraphics[width=0.94\columnwidth]{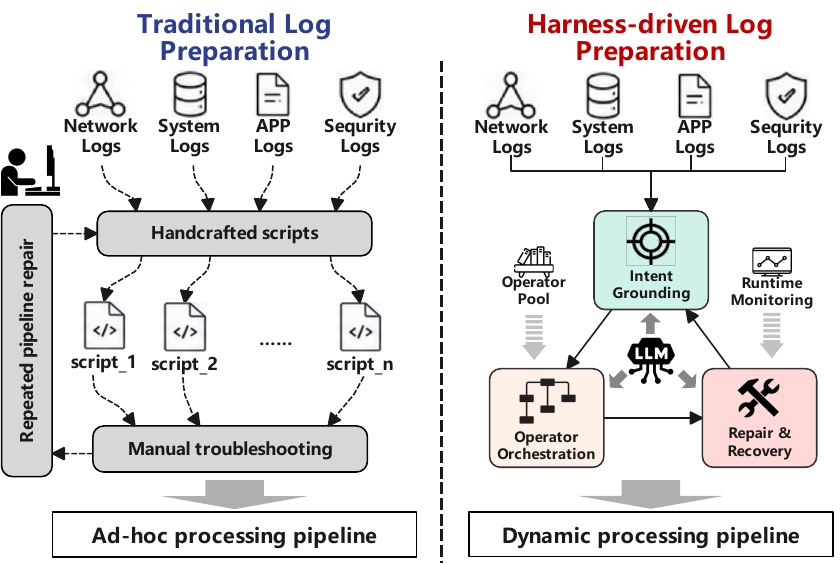}}
	\caption{A paradigm shift from human-crafted pipelines to entity-centric Harness-driven log data preparation.}  
	\label{paradigm_comparison}
    \vspace{-1.5em}
\end{figure}

\vspace{0.5em}
\noindent \textbf{\textit{Our proposal}}.
In this paper, we propose Forge-LLM, an LLM-driven execution harness for log data preparation that shifts the development of log preparation workflows from manually engineered pipelines to adaptive execution over heterogeneous log environments.
As illustrated in Fig.~\ref{paradigm_comparison}, Forge-LLM rethinks log preparation as an entity-grounded execution process, where user intents are grounded into executable operators, dynamically organized into execution graphs, and continuously stabilized through runtime validation and recovery.
To address Challenge 1, we introduce a \textbf{standardized operator pool} consisting of reusable log-specific operators designed for log processing, including temporal alignment, entity matching, and cross-source correlation.
These operators can be flexibly composed to construct log preparation workflows, replacing manually designed transformation pipelines with a structured and reusable operator-based formulation.
To address Challenge 2, we propose an \textbf{Entity-grounded Execution Graph Synthesis} mechanism that constructs execution graphs organized around shared entities such as users, hosts, and processes.
It leverages these entities to coordinate operators over heterogeneous logs, producing an execution graph for structured log preparation across multiple sources.
To address Challenge 3, we design a \textbf{Runtime-driven Self-stabilization} mechanism that enables continuous verification and adaptive recovery during execution.
Rather than treating execution as a one-shot process, it performs hierarchical runtime validation over operator outputs and execution states, identifying inconsistencies before they propagate across the execution graph.
Detected violations are then mapped to structured recovery actions to ensure stable execution under dynamic and uncertain log environments.

\vspace{0.5em}
\noindent \textbf{\textit{Experiments and Contributions}}.
Forge-LLM achieves the best preparation quality on all three benchmarks (PIS/ES/OE), retaining up to 100\% of expert-crafted preprocessing performance on downstream anomaly detection, lateral movement detection, and insider threat detection tasks.
Under injected execution perturbations, runtime self-stabilization restores execution success from 10\% to 82--94\% and output equivalence from 8\% to 81--96\%.
The main contributions of our work are summarized as follows:
\begin{itemize}[leftmargin=*,nosep]

\item We propose \textbf{Forge-LLM}, an LLM-driven execution harness for log data preparation that unifies operator orchestration, entity-grounded execution graph construction, and runtime self-stabilization into a runtime-reconfigurable execution framework over heterogeneous log environments.

\item We design a standard operator pool of reusable log-specific operators that capture core log transformation behaviors, enabling compositional construction of execution graphs beyond manually engineered pipelines.

\item We introduce an entity-grounded execution graph synthesis mechanism that organizes graph construction around shared entities, enabling consistent cross-source log preparation through entity-centered execution structures.

\item We develop a runtime-driven self-stabilization mechanism that performs hierarchical validation and structured recovery during execution, enabling robust and adaptive log preparation under evolving and uncertain conditions.

\end{itemize}

\section{Related work}
\subsection{Log data preparation}
System logs are ubiquitous in modern information systems, recording heterogeneous runtime events in diverse formats and granularities~\cite{DBLP:journals/tkde/ZhangQCRCP23}.
Log data preparation typically includes parsing and structuring, template extraction, and task-oriented transformation.
Due to the diversity of downstream tasks and models, existing automated log data preparation studies mainly focus on log parsing and template extraction, and can generally be categorized into structure-based and semantic-based methods~\cite{DBLP:conf/cikm/SongYZLYMC25}.

\vspace{0.5em}
\noindent \textbf{\textit{Structure-based log parsing.}}.
Structure-based log parsers extract templates through handcrafted rules or syntactic patterns such as regular expressions.
Representative methods include Drain~\cite{DBLP:journals/corr/abs-1806-04356,DBLP:conf/icws/HeZZL17}, which organizes log messages using a fixed-depth parsing tree, Spell~\cite{DBLP:conf/icdm/Du016,DBLP:journals/tkde/DuL19}, which incrementally clusters logs based on Longest Common Subsequence (LCS) similarity~\cite{DBLP:journals/jacm/Maier78}, and SLCT~\cite{1251233}, which identifies log templates by mining frequent token patterns like Apriori-based frequent itemset discovery~\cite{DBLP:conf/vldb/AgrawalS94}.
While effective for stable log formats, these methods often exhibit limited scalability and poor adaptability to evolving or previously unseen logs.

\vspace{0.5em}
\noindent \textbf{\textit{Semantic-based log parsing.}}.
Semantic-based log parsers leverage neural representation learning and language modeling techniques to capture latent semantic patterns in log messages for template extraction.
Early approaches mainly rely on deep neural networks to learn semantic embeddings of logs. 
For example, several studies~\cite{DBLP:conf/pkdd/ThalerMP17,DBLP:conf/icse/RandM21,DBLP:journals/smr/RuckerM22} employ Recurrent Neural Networks (RNNs) to encode log messages and infer templates through embedding-based clustering or classification. 
NuLog~\cite{DBLP:conf/pkdd/NedelkoskiBACK20} further introduces a self-supervised masked language modeling strategy to learn log representations and generate templates.
% while LogStamp~\cite{DBLP:journals/sigmetrics/TaoMCZLDHZWY22} adopts pre-trained bidirectional transformers to support online log parsing.
%
More recently, Large Language Models (LLMs)~\cite{DBLP:journals/jmlr/RaffelSRLNMZLL20,DBLP:journals/corr/abs-2302-13971,DBLP:conf/iclr/ZengLDWL0YXZXTM23} have demonstrated strong semantic reasoning capabilities and are increasingly applied to log parsing tasks. 
Existing studies mainly explore prompt engineering, in-context learning, and lightweight fine-tuning to adapt LLMs for template extraction. 
For instance, Le and Zhang~\cite{DBLP:journals/corr/abs-2306-01590} investigate prompt-guided log parsing with ChatGPT, while Parse-LLM~\cite{DBLP:conf/cikm/SongYZLYMC25} reformulates log parsing as a variation-aware text comparison task to support prior-free parsing under unknown system environments. 

Despite advances in automated log parsing and pipeline abstraction, existing methods still rely on coarse-grained and predefined processing assumptions, limiting their adaptability to heterogeneous and evolving log environments.

\subsection{Automated data preparation}
As scaling laws~\cite{DBLP:journals/corr/abs-2203-15556,DBLP:conf/nips/SorscherGSGM22} continue to emphasize the importance of data quantity and quality for model performance, traditional data preparation approaches based on ad hoc scripts and rigid pipelines are becoming increasingly inadequate.
Recent automated data preparation systems address this challenge by introducing reusable operators and generalized pipelines for scalable data cleaning, filtering, formatting, and high-quality data synthesis.
For example, Data-Trove~\cite{penedo2024datatrove} provides a scalable and extensible framework for large-scale web-scale data processing, supporting modular data extraction, filtering, deduplication, and dataset curation workflows.
Similarly, NeMo Curator~\cite{nvidia2024nemo_tech} introduces a GPU-accelerated and modular framework for large-scale LLM data curation, supporting scalable filtering, deduplication, classification, and synthetic data generation pipelines.
However, these systems still primarily rely on manually composed workflows and predefined processing stages, limiting their adaptability and automation in complex data preparation scenarios.
To improve composability and semantic automation, Data-Juicer~\cite{DBLP:conf/sigmod/Chen0MCPGGXLGLD24} formulates multimodal data preparation as compositions of reusable operators, enabling unified workflows for data analysis, cleaning, synthesis, and annotation across diverse modalities.
More recently, DataFlow~\cite{DBLP:journals/corr/abs-2512-16676} further extends this paradigm by introducing an LLM-centric and agent-driven framework that supports modular operator composition and automatic pipeline construction from natural-language specifications.

However, existing automated data preparation frameworks still largely treat data transformation as isolated file-level processing, making them insufficient for log data preparation, where meaningful analysis often requires semantic reconstruction across heterogeneous and entity-linked event streams from evolving systems.

\begin{figure*}[htbp]
	\centerline{\includegraphics[width=0.92\textwidth]{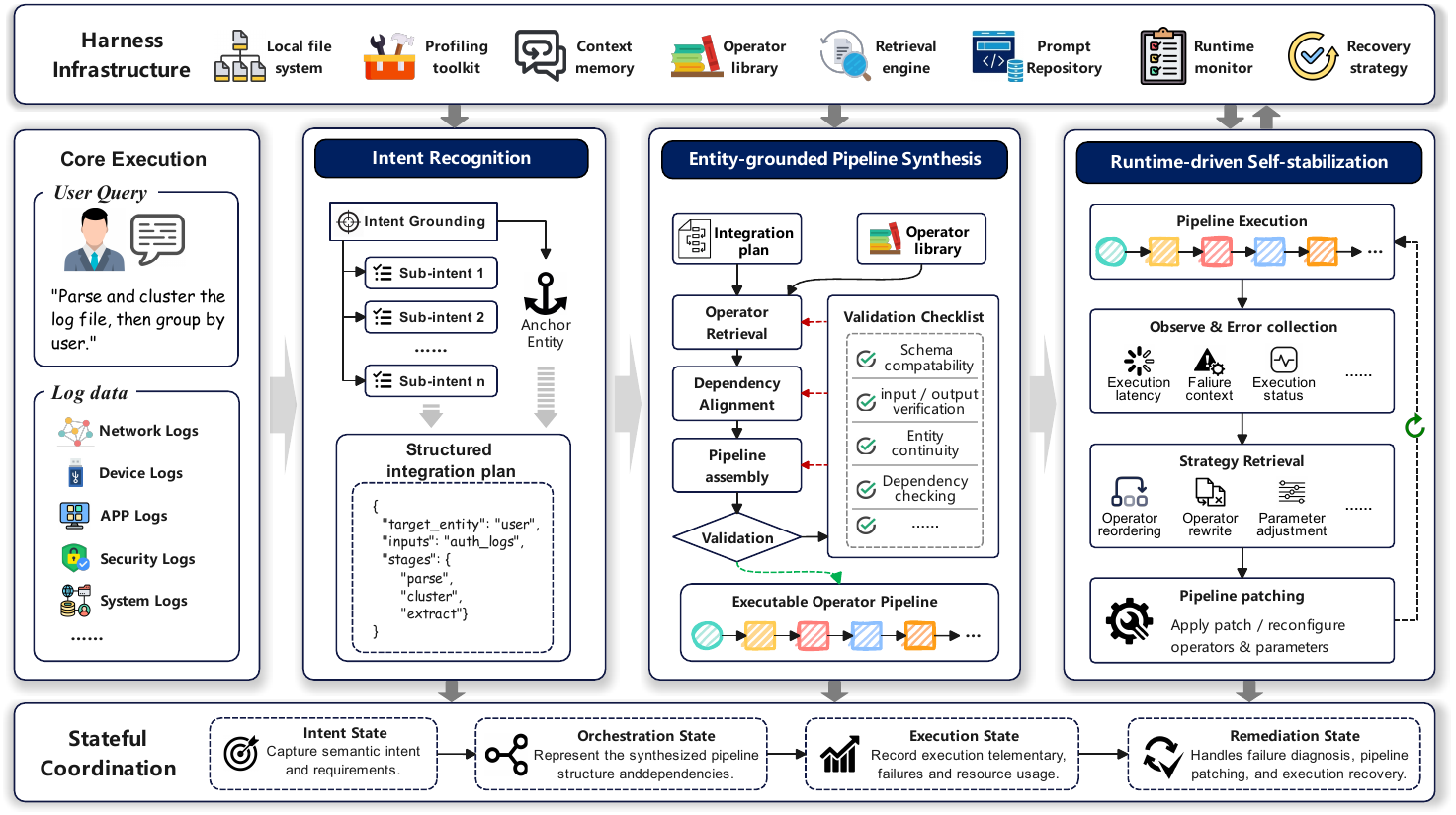}}
	\caption{Overview of Forge-LLM, which integrates joint intent grounding, entity-grounded pipeline synthesis, and runtime-driven self-stabilization over a shared Stateful Coordination infrastructure.}
	\label{frame}
	\label{overall_framework}
\end{figure*}

\section{Forge-LLM Foundation}

\subsection{Design Objectives and Execution Model}

Real-world log preparation tasks exhibit three fundamental challenges: cross-source entity dependencies, continuously evolving schemas, and strong failure propagation across transformation stages.
These characteristics make static stage-wise pipelines insufficient for reliable log preparation over dynamic environments.
Accordingly, Forge-LLM is designed around three objectives:

\begin{enumerate}[leftmargin=*,nosep,label=\arabic*.]
    \item \textbf{Evolution-aware Generalization}, which enables log preparation workflows to remain effective under evolving information systems, schema variations, and changing log formats without requiring rigid pipeline redesign.

    \item \textbf{Semantic Continuity}, which keeps entity behaviors semantically connected across heterogeneous log sources.
    
    \item \textbf{Runtime Stabilization}, which continuously detects and repairs execution inconsistencies before errors propagate across processing stages.
\end{enumerate}

To jointly satisfy these objectives, Forge-LLM adopts an \textbf{entity-grounded execution graph} that organizes log preparation around persistent entities rather than static stage-wise pipelines.
Within the graph, operators serve as atomic transition units, enabling flexible construction of execution graphs under evolving information systems and changing log schemas.
To preserve semantic continuity across heterogeneous log sources, Forge-LLM maintains a persistent runtime state for core entities throughout execution, in which operators continuously update shared entity states via structured transitions.
To prevent failure propagation, Forge-LLM further performs continuous runtime validation over intermediate results and triggers corrective recovery once inconsistencies are detected.
The overall architecture of Forge-LLM is illustrated in Fig.~\ref{overall_framework}.

\subsection{Runtime Infrastructure}

The entity-grounded execution graph defines the logical organization of log preparation, while reliable execution requires persistent runtime coordination across operators and processing stages.
To support this process, Forge-LLM maintains a runtime infrastructure centered on persistent runtime states, which are incrementally updated throughout execution to preserve cross-stage semantic consistency.
The infrastructure consists of three tightly coupled components: Runtime State Coordination for runtime state management, Hierarchical Runtime Validation for continuous execution verification, and Runtime Support for LLM-driven execution and recovery orchestration.

\subsubsection{Runtime State Coordination}

\begin{figure}[htbp]
	\centerline{\includegraphics[width=0.9\columnwidth]{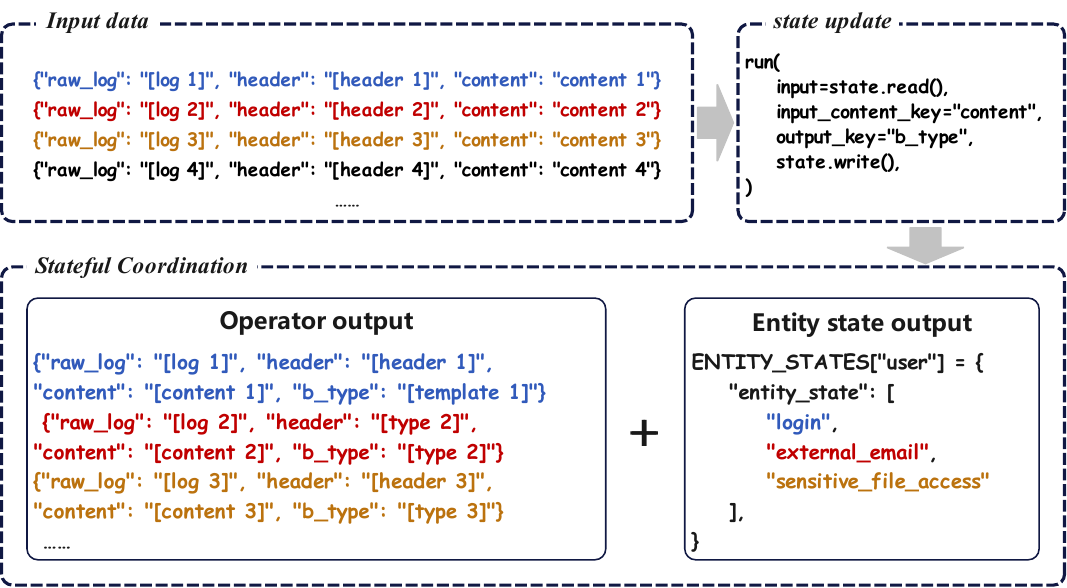}}
	\caption{Runtime State Coordination mechanism in Forge-LLM, where operators continuously read and update persistent entity states to enable cross-stage semantic propagation and runtime-revisable execution.}
	\label{frame}
	\label{stateful_coordination}
\end{figure}

At the core of Forge-LLM’s runtime infrastructure lies the \textbf{Persistent Runtime State}, a shared execution substrate that maintains entity-level semantic context across the entire execution graph. 
Rather than relying on isolated pipeline stages, operators are organized around this shared state, allowing execution semantics to evolve through continuous updates. 
Each runtime state captures both the current entity status and incremental updates induced by operator outputs, thereby forming a unified representation of execution progress.

To facilitate this, the Runtime State Coordination mechanism provides a minimal interface that strictly decouples operator logic from state management. Operators interact with the Persistent Runtime State through two primitives:
\begin{itemize}[leftmargin=*,nosep]
    \item \texttt{read(entity\_id)}: access the current state of an entity.
    \item \texttt{write(entity\_id, $\Delta$ state)}: apply incremental state updates produced by operator execution.
\end{itemize}
This design enables indirect coordination via shared state transitions instead of explicit stage-wise communication, ensuring consistent semantic propagation across heterogeneous processing stages. 
As illustrated in Fig.~\ref{stateful_coordination}, operators interact through these read-write updates, forming a state-mediated execution loop.

\subsubsection{Hierarchical Runtime Validation}
Log preparation is often a long-horizon process, where early-stage parsing or entity alignment errors may cascade through subsequent transformation stages.
To mitigate this, Forge-LLM introduces a Hierarchical Runtime Validation mechanism that enforces multi-level constraints across the execution graph, ensuring state transition integrity at granularities ranging from operator-level to system-wide.
This mechanism defines a four-layered validation hierarchy operating over runtime state transitions:

\vspace{0.3em}
\noindent\textbf{\textit{Execution Prerequisite Consistency}}.
This layer ensures that an operator is executable under the current runtime state by checking compatibility between operator requirements and available entity states.
Pre-execution hooks retrieve the relevant entity state and operator specification from the coordination layer, verifying whether required inputs and dependencies are satisfied before execution begins.
Violations prevent execution scheduling and trigger adaptive operator revision.

\vspace{0.3em}
\noindent\textbf{\textit{Execution Graph Structural Validity}}.
This layer verifies the structural correctness of dynamically constructed execution graphs prior to or during execution scheduling
Pre-execution hooks inspect operator dependencies and execution ordering constraints to ensure acyclic and dependency-complete execution plans.
Invalid graphs are rejected before execution, preventing structurally inconsistent ones from entering the runtime.

\vspace{0.3em}
\noindent\textbf{\textit{Operator Output Correctness}}.
This layer verifies whether operator outputs conform to state update constraints defined by operator specifications.
Post-execution hooks collect updated entity states produced by operators and check for violations such as missing state updates, inconsistent field modifications, or invalid state transitions.
Detected violations generate correction signals to prevent propagation of incorrect intermediate states.

\vspace{0.3em}
\noindent\textbf{\textit{Entity State Coherence}}.
This layer enforces consistency constraints over persistent entity states across heterogeneous sources during execution.
Runtime hooks monitor cross-source entity state evolution within the coordination layer, detecting violations such as identity conflicts, inconsistent state fields, or incompatible state updates.
Coherence violations trigger global consistency alerts to maintain stable entity-level state evolution throughout the execution lifecycle.

Validation outcomes from all runtime validation layers are propagated to downstream control modules, where they are used to guide orchestration, stabilization, and recovery decisions, thereby preventing invalid state transitions from cascading across subsequent execution stages.

\subsubsection{Execution Support Component}

To enable controllable and adaptive execution, Forge-LLM introduces an Execution Support Component that provides runtime execution control and failure recovery capabilities.
This component provides two core capabilities: 
(i) a unified LLM Serving Interface that standardizes model invocation over runtime states, and 
(ii) an Execution Recovery Codex that formalizes failure semantics and enables structured, policy-driven recovery and execution repair during runtime.

\vspace{0.3em}
\noindent\textbf{\textit{Execution Recovery Codex}}.
Building upon hierarchical runtime validation, Forge-LLM introduces an Execution Recovery Codex that translates validation outcomes into structured recovery actions.
The codex formalizes common runtime failure patterns and associates each failure category with a corresponding recovery policy, enabling validation-driven execution repair.
When a validation violation is detected, the corresponding codex policy is selected according to the scope and severity of the failure, forming a closed-loop mechanism between validation and recovery.
Recovery policies are organized according to the granularity of intervention:

\begin{itemize}[leftmargin=*,nosep]
    \item \texttt{Parameter\_Refill}: supplements missing or inconsistent inputs to satisfy operator execution requirements.

    \item \texttt{Operator\_Reselection}: substitutes a failing operator with an alternative operator capable of achieving the same semantic objective.
    
    \item \texttt{Operator\_Rewrite}: revises operator specifications or execution logic to resolve detected semantic or structural violations.
    
    \item \texttt{Pipeline\_Reconstruction}: reorganizes execution dependencies and operator compositions to restore global execution coherence after cascading failures.
\end{itemize}

\begin{figure}[t]
	\centerline{\includegraphics[width=0.9\columnwidth]{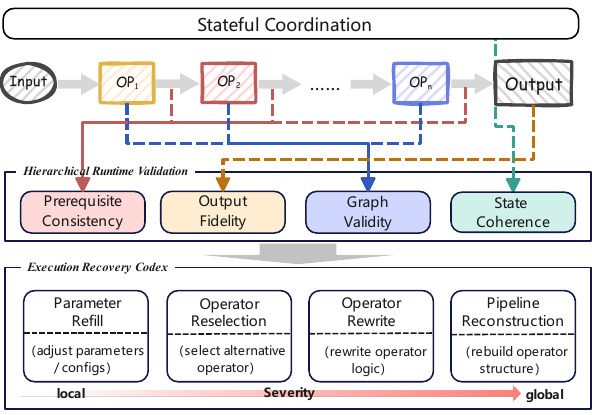}}
	\caption{Execution Recovery Codex in Forge-LLM. Runtime validation signals are mapped to hierarchical recovery policies for closed-loop execution stabilization.}
	\label{frame}
	\label{remediation_loop}
\end{figure}

A schematic overview of the recovery workflow is illustrated in Fig.~\ref{remediation_loop}, where validation outcomes are progressively transformed into recovery actions, enabling self-stabilizing execution under evolving log environments.

\vspace{0.3em}
\noindent\textbf{\textit{LLM Serving Interface}}.
LLM-driven execution in Forge-LLM is supported by a unified serving interface that decouples operator logic from heterogeneous model backends.
The interface exposes a high-level invocation abstraction that accepts structured runtime contexts, including user intent, system constraints, and optional output specifications for constrained generation.
This abstraction supports both free-form and structured generation while shielding operators from backend-specific concerns such as batching, request routing, retry handling, and rate limiting.
The interface is compatible with both local inference engines (e.g., vLLM~\cite{kwon2023efficient}, SGLang~\cite{DBLP:conf/nips/ZhengYXS0YCKSGB24}) and remote API-based models (e.g., ChatGPT~\cite{DBLP:conf/nips/BrownMRSKDNSSAA20}, Gemini~\cite{DBLP:journals/corr/abs-2312-11805}), enabling flexible deployment across heterogeneous execution environments.
By decoupling model serving from operator implementation, the interface enables seamless backend substitution without modifying execution logic.
It also facilitates systematic evaluation of different foundation models under identical execution semantics.

\subsection{Standard Operator Pool}
Forge-LLM models log preparation as a composition of state transitions and introduces a unified operator abstraction to realize them.
Each operator encapsulates a well-defined operation and serves as a basic execution unit of the entity-grounded execution graph, collectively forming a Standard Operator Pool for task-specific workflow construction.

\subsubsection{Operator Taxonomy}
Coupling multiple state transitions within a single operator obscures transition boundaries, thereby reducing operator compositionality.
To address this issue, Forge-LLM adopts the principle of Separation of Concerns (SoC)~\cite{DBLP:conf/icse/TarrOHS99}, enforcing an orthogonal operator design in which each operator is responsible for a single, fine-grained state transition over entity states.
Based on the intrinsic structure of entity state evolution in log preparation~\cite{DBLP:conf/cikm/SongYZLYMC25}, these transitions naturally form a multi-stage progression, giving rise to four complementary operator categories:

\vspace{0.3em}
\noindent\textbf{\textit{Parsing operators}} convert raw heterogeneous logs into structured event representations associated with entity states.
They extract essential attributes such as event content, timestamps, and basic semantics to enable downstream processing.

\vspace{0.3em}
\noindent\textbf{\textit{Normalization operators}} align heterogeneous event representations into a consistent entity-level format.
They resolve entity identity conflicts and standardize schema structures across different log sources.

\vspace{0.3em}
\noindent\textbf{\textit{Behavioral organization operators}} organize normalized events into coherent behavioral structures for each entity.
They group temporally and semantically related events to form interpretable behavioral patterns.

\vspace{0.3em}
\noindent\textbf{\textit{Semantic enrichment operators}} enhance behavioral representations with additional contextual and task-relevant semantic information.
They refine entity-level representations to support downstream analysis and reasoning tasks.

\subsubsection{Operator Execution Abstraction}
Operators in Forge-LLM are represented through a unified execution abstraction that standardizes how state transitions are specified, validated, and executed within the entity-grounded execution graph.
Each operator is defined through a standardized execution contract consisting of:
\begin{itemize}[leftmargin=*,nosep]
    \item \textbf{Preconditions}, defining the required input entity states and execution readiness conditions.

    \item \textbf{State Transition}, specifying the transformation applied to entity states during execution.

    \item \textbf{Expected Outputs}, defining the resulting entity state updates after execution.

    \item \textbf{Validation Constraints}, specifying correctness conditions over both input and output states to ensure execution consistency.
\end{itemize}

This contract provides a unified specification for defining operator behavior, enabling consistent execution and validation across heterogeneous operators.

\section{Execution Workflow}
Building on the persistent runtime infrastructure, the execution workflow specifies how entity-grounded execution graphs are constructed, executed, and continuously refined under state-driven coordination and hierarchical validation.
The workflow is organized into three tightly coupled stages: joint intent grounding, entity-grounded execution graph synthesis, and runtime-driven self-stabilization.

\subsection{Joint Intent Grounding}
Natural language requests typically describe high-level preparation objectives rather than executable processing procedures. Bridging the gap between user intent and executable execution graphs therefore requires a grounding process that connects abstract objectives with executable operator capabilities.
To address this issue, Forge-LLM introduces Joint Intent Grounding, which transforms ambiguous requests into explicit transition requirements that are subsequently grounded against executable operators.
Here, ``joint'' refers to the simultaneous grounding of (i) semantic intent, (ii) transition requirements, and (iii) executable operator capabilities provided by the Standard Operator Pool.
Forge-LLM performs operator-constrained intent grounding by decomposing high-level objectives into fine-grained transition requirements and aligning them with executable operators in the Standard Operator Pool.

Specifically, an Intent Analysis Agent incrementally refines user intent into intermediate transition requirements describing required state transitions, such as event parsing, entity alignment, temporal correlation, and behavioral aggregation. To ensure execution compatibility, these requirements are matched against the Standard Operator Pool through retrieval-based operator matching. The retrieval process jointly considers semantic alignment, operator preconditions, and execution-state compatibility, ensuring that selected operators remain both semantically consistent and executable under the current runtime context.
The grounded requirements and retrieved operators are then organized into a canonical intermediate representation termed the \textit{Structured Integration Plan (SIP)}. The SIP serves as the interface between intent grounding and execution graph synthesis, encoding target entities, transition requirements, and matched operator functional descriptions in a graph-synthesis-ready format.
For example, a user-level preparation objective can be grounded into the following structured specification:

\begin{myalgorithm}{Example of Joint Intent Grounding}
\small
\begin{algorithmic}[1]
\Statex \textbf{User Query:}
\Statex ``Correlate login, email, and HTTP logs across users with temporal alignment constraints and construct a heterogeneous interaction graph.''

\vspace{0.3em}
\Statex \textbf{Data Sources:}
\Statex \{\texttt{login\_logs}, \texttt{email\_logs}, \texttt{http\_logs}\}

\vspace{0.5em}
\Statex \textbf{Structured Integration Plan (SIP):}
\State target\_entity $\gets$ ``user''

\State transition\_requirements $\gets$ \{
\State \hspace{1.5em} ``Align entities across heterogeneous log sources'',
\State \hspace{1.5em} ``Perform temporal correlation over user activities'',
\State \hspace{1.5em} ``Aggregate behavior into heterogeneous graph structure''
\State \}
\end{algorithmic}
\end{myalgorithm}

The generated SIP does not constitute an executable workflow itself; instead, it captures the required state transitions and associated operator constraints, enabling downstream graph construction to operate over semantically grounded and operator-compatible specifications rather than raw natural language inputs.

\subsection{Entity-grounded Execution Graph Synthesis}
The generated SIP encodes transition requirements, but does not specify how these requirements are instantiated into an executable execution graph.
To realize this transformation, Forge-LLM introduces Entity-grounded Execution Graph Synthesis, which progressively converts the SIP into an execution graph coordinated through shared runtime states.
This synthesis process is implemented by two agents: (i) an operator recommender, which identifies and orders executable operators that satisfy the specified transition requirements, and (ii) an execution graph builder, which instantiates operator parameters and assembles the final execution graph structure.

\vspace{0.3em}
\noindent\textbf{\textit{Operator Recommender}}.
\noindent\textbf{\textit{Operator Recommender}}.
Forge-LLM employs an Operator Recommender to derive an execution-valid operator sequence from the Structured Integration Plan.
Rather than relying solely on the transition requirements specified in the SIP, the recommender also incorporates runtime observations from target log sources to guide operator selection.
Specifically, lightweight sampling is applied to log sources to expose representative event fields, schemas, and structural patterns, revealing the characteristics of the input data.
The transition requirements specified in the SIP are then jointly considered with these sampled observations and matched against operator descriptions to identify candidate operators that satisfy the required state transitions.

Building upon the Hierarchical Runtime Validation infrastructure, the recommender then verifies whether operator prerequisite and execution ordering constraints can be satisfied through valid state transitions.
Operators that violate these constraints are iteratively replaced via \texttt{Operator\_Reselection}, yielding a valid operator sequence for downstream execution graph construction.

\vspace{0.3em}
\noindent\textbf{\textit{Execution Graph Builder}}.
Given the validated operator sequence, Forge-LLM employs an Execution Graph Builder to construct the final execution graph.
However, the sequence alone does not fully determine how individual operators should be configured for execution.
The builder resolves missing operator parameters using information derived from user requirements and available runtime states, including target entities, temporal windows, and aggregation granularity.
The builder then assembles the execution graph by binding outputs produced by upstream operators to the runtime states consumed by downstream operators, forming a state-transition structure over the Persistent Runtime State.
The resulting execution graph serves as the executable realization of the Structured Integration Plan, with operator sequencing, parameter configurations, and runtime-state dependencies fully specified.

\subsection{Runtime-driven Self-stabilization}
Although the execution graph provides a validated realization of the Structured Integration Plan, it does not guarantee correct execution under runtime conditions.
Unforeseen schema variations, runtime state inconsistencies, and operator capability mismatches may still emerge during execution.
To address these issues, Forge-LLM introduces a Runtime-driven Self-stabilization process that enables runtime corrective adaptation over persistent runtime states.
Building upon Hierarchical Runtime Validation and the Execution Recovery Codex, Forge-LLM detects emerging execution violations and applies recovery policies to maintain execution correctness and stability.

\vspace{0.3em}
\noindent\textbf{\textit{Runtime Debugger}}.
When execution violations are detected, Forge-LLM activates a Runtime Debugger to diagnose the underlying failure causes and identify appropriate recovery strategies.
The debugger aggregates validation signals produced by the Hierarchical Runtime Validation mechanism and analyzes the associated execution traces to localize failures arising from invalid state transitions, incompatible operator outputs, and cross-entity state inconsistencies.
To ensure consistent and controllable recovery behavior, diagnosed failures are mapped to predefined recovery policies maintained in the Execution Recovery Codex, producing structured diagnostics that describe the failure scope and corresponding recovery strategy.
In particular, these diagnostics are supplied to the Operator Rewriter, enabling failure-aware operator refinement conditioned on diagnosed failures, sampled data characteristics, and intended transition requirements.

\vspace{0.3em}
\noindent\textbf{\textit{Operator Rewriter}}.
For localized operator-level failures, Forge-LLM employs an Operator Rewriter to repair operators without reconstructing the execution graph.
The rewriter is activated by the Runtime Debugger and receives the original operator implementation together with failure diagnostics, sampled data characteristics, and intended transition requirements.
Based on this information, the rewriter revises the operator to restore execution correctness while preserving the intended transition requirements.
To minimize unintended side effects, rewriting follows a minimal-modification principle that restricts revisions to failure-related portions of the operator whenever possible.

After rewriting, the repaired operator is re-executed within the current execution graph.
Successful repairs are committed back to the execution graph, while failed executions are redirected to the Runtime Debugger for further diagnosis, forming an iterative validation-driven self-repair loop.

\section{Evaluation of Forge-LLM}

\subsection{Experiments setup}
We list several research questions (RQs) to guide the experiments and verify the effectiveness of our proposal.
\begin{enumerate}[nosep, align=left, leftmargin=*]
	\item[\bf{RQ1}:] \textit{For Challenge 1},  can Forge-LLM correctly generate executable execution graphs from natural language log preparation specifications?
    \item[\bf{RQ2}:] \textit{For Challenge 2}, can Forge-LLM construct consistent cross-source entity-centric log organizations that preserve behavioral continuity across heterogeneous logs?
    \item[\bf{RQ3}:] \textit{For Challenge 3}, can Forge-LLM detect and repair execution graph errors during runtime through self-stabilization mechanisms?
    \item[\bf{RQ4}:] Which components of Forge-LLM are most critical to execution graph construction, entity grounding, and runtime stabilization?
    \item[\bf{RQ5}:] How does Forge-LLM compare with manual and baseline pipeline construction in terms of cost and execution overhead?
    \item[\textbf{RQ6}:] Do Forge-LLM-processed logs improve the performance of standard anomaly detection models compared to raw logs and baseline preprocessing methods?
\end{enumerate}

\subsubsection{Benchmark Datasets}

The benchmark is built upon LogPub~\cite{DBLP:journals/corr/abs-2308-10828}, CERT~\cite{DBLP:conf/sp/GlasserL13}, and LANL~\cite{Kent2016CyberSD}, which collectively cover three representative categories of real-world logs: system event logs, enterprise behavioral activity logs, and enterprise security audit logs.
Together, they cover the major structural characteristics and preparation requirements encountered in real-world log analytics.

\vspace{0.3em}
\textbf{\textit{LogPub}} is a benchmark of system-generated logs collected from diverse software systems, including distributed systems, operating systems, and cloud services. It contains representative datasets such as BGL, Hadoop, and HDFS, covering a wide range of real-world system logging scenarios.

\vspace{0.3em}
\textbf{\textit{CERT}} is an enterprise behavioral log dataset for insider threat research. It contains heterogeneous user activities, including logon, email, HTTP, and device logs, providing realistic multi-source behavioral data for security analytics.

\vspace{0.3em}
\textbf{\textit{LANL}} is an enterprise cybersecurity audit dataset collected from a large production network. It contains authentication, DNS, process, and network flow logs, representing large-scale security monitoring and attack analysis scenarios.

These datasets serve as the source for constructing the benchmark tasks described below.

\subsubsection{Task Set Construction}
Existing log analysis benchmarks evaluate specific tasks (e.g., log parsing and anomaly detection), rather than end-to-end log data preparation.

To address this limitation, we construct a task set through a \textit{Literature-grounded Normalization} procedure. 
Specifically, we collect representative log analysis pipelines from prior studies on LogPub-, CERT-, and LANL-based datasets, spanning rule-based approaches~\cite{DBLP:conf/icws/HeZZL17,DBLP:journals/tkde/DuL19}, sequential models~\cite{DBLP:conf/ccs/Du0ZS17,DBLP:conf/iccS/YuanCSLTF18}, graph-based models~\cite{DBLP:journals/tifs/CaiWXLZLY24,DBLP:conf/icse/0002SL24}, and LLM-based pipelines~\cite{DBLP:conf/cikm/SongYZLYMC25,DBLP:journals/corr/abs-2408-08902,DBLP:conf/www/SongYZZKLZ26}. 
For each pipeline, we extract the complete data preparation process preceding downstream analysis and normalize it into an executable task. Each task is represented as an ordered sequence of atomic log operations (e.g., parsing, normalization, and entity organization).
As a study may contain multiple preparation workflows, multiple tasks can be derived from a single study.

\begin{figure}[t]
	\centering
    \begin{subfigure}[t]{0.7\columnwidth}
		\includegraphics[width=\textwidth]{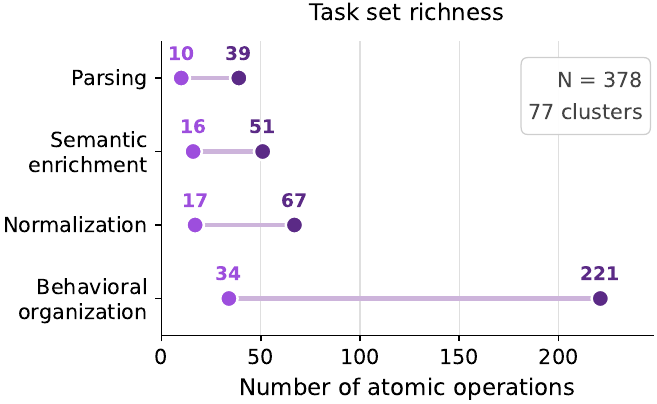}
		% \vspace*{-1.5\baselineskip}
		\caption{Task set richness by operation category. Light dots for semantic clusters; dark dots for operation instances. $N$ for total operation instances.}
		\label{task_richness}
	\end{subfigure}  
    \hfill
	\begin{subfigure}[t]{0.7\columnwidth}
		\includegraphics[width=\textwidth]{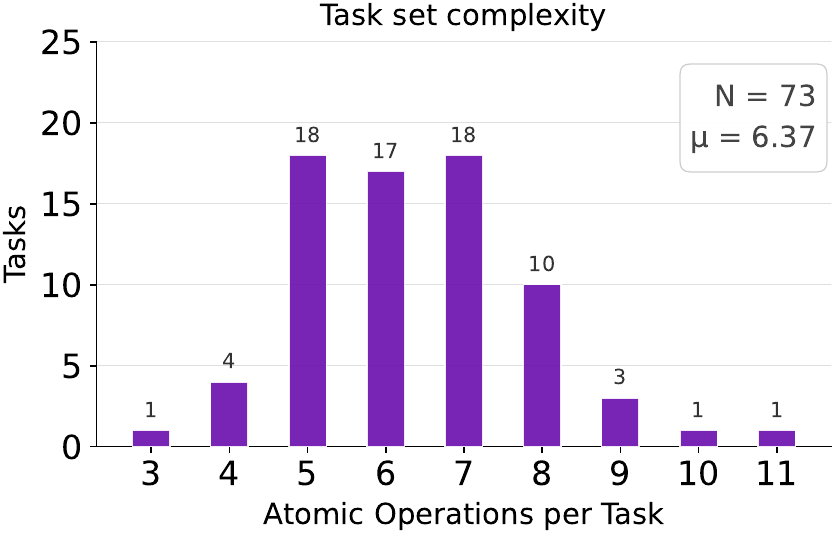}
		% \vspace*{-1.5\baselineskip}
		\caption{Task complexity distribution. $N$ for number of tasks; $\mu$ for mean number of atomic operations per task.}
		\label{task_complexity}
	\end{subfigure}
	\caption{Statistics of the task set.}
	\label{task_set}
\end{figure}

Applying this procedure, we obtain over 100 log preparation tasks from more than 70 representative studies. 
Figure~\ref{task_set} summarizes the diversity of the benchmark from two perspectives: operation richness across semantic categories and task complexity measured by the number of atomic operations.
Each normalized task follows the unified format shown in Table~\ref{tasks}, consisting of five fields: task ID, instruction, log input, preparation objective, and reference prepared dataset, which together define the preparation requirement and its reference output.

\begin{table}[t]
\centering
\caption{Task instance format.}
\label{tasks}
\small
\begin{tabularx}{0.9\columnwidth}{p{0.29\columnwidth}X}
\toprule
\textbf{Item} & \textbf{Description} \\
\midrule
Task ID & Identifier of the log preparation task. \\
Instruction & Natural language task description. \\
Log Input & Input log data. \\
Objective & Target preparation goal. \\
Reference Prepared Dataset & Reference prepared dataset, including the expected schema and content. \\
\bottomrule
\end{tabularx}
\end{table}

\subsubsection{Evaluation Metrics}
Unlike general-purpose data preparation, log preparation organizes entities, events, and heterogeneous log sources into task-specific datasets.
As a result, downstream task performance provides only an end-to-end assessment and cannot diagnose failures in requirement interpretation, workflow execution, or output generation.
Therefore, based on the task specification, we introduce three metrics to directly evaluate the generated workflow:
\begin{itemize}[leftmargin=*,nosep]
    \item \textbf{Preparation Intent Satisfaction (PIS)}, measures whether the generated workflow satisfies the specified preparation requirements.

    \item \textbf{Execution Success (ES)}, measures whether the generated workflow can be executed successfully from start to finish.

    \item \textbf{Output Equivalence (OE)}, measures whether the prepared dataset is equivalent to the reference prepared dataset defined by the task.
\end{itemize}

Together, these metrics evaluate log preparation quality from three complementary perspectives: requirement understanding, workflow execution, and output generation.

\subsection{Pipeline Assembly Capability}

\begin{table*}[t]
\begin{spacing}{1.2}
\centering
\caption{Performance comparison of Forge-LLM with seven baselines for insider threat detection. The best and second-best results are boldfaced and underlined, respectively. }
\label{overall_performance}
% 将 tabular 改为 tabularx，宽度设为 \linewidth
\begin{tabularx}{0.95\linewidth}{llXXXXXXXXX} 
\toprule
\multirow{2}{*}{Category} & \multirow{2}{*}{Method} & \multicolumn{3}{c}{LogPub} & \multicolumn{3}{c}{CERT} & \multicolumn{3}{c}{LANL} \\
\cmidrule(lr){3-5} \cmidrule(lr){6-8} \cmidrule(lr){9-11}
 & & \multicolumn{1}{c}{PIS} & \multicolumn{1}{c}{ES} & \multicolumn{1}{c}{OE} & \multicolumn{1}{c}{PIS} & \multicolumn{1}{c}{ES} & \multicolumn{1}{c}{OE} & \multicolumn{1}{c}{PIS} & \multicolumn{1}{c}{ES} & \multicolumn{1}{c}{OE} \\ \hline
\multirow{2}{*}{Prompting} 
& Direct-LLM              & 86.59   & 88.18   & 79.61  & 83.52  & 82.35  & 76.67  & 85.27  & 86.18  & 78.61  \\
& CoT-LLM                 & 88.92   & 90.31   & 82.17  & 84.27  & 84.18  & 79.34  & 87.08  & 89.26  & 81.58  \\ \hline
\multirow{2}{*}{\begin{tabular}[c]{@{}l@{}}Agent\\ Framework\end{tabular}} 
& \begin{tabular}[c]{@{}l@{}}Langgraph \end{tabular} & 90.48 & 92.50 & 87.52 & 85.24 & 85.79 & 83.29 & 89.19 & 90.78 & 86.48 \\
& AutoGen                 & 91.57   & 92.05   & 87.39  & 89.19  & 84.92  & 84.07  & 88.94  & 91.03  & 86.37  \\ \hline
\multirow{3}{*}{\begin{tabular}[c]{@{}l@{}}Prep \\ System\end{tabular}} 
& DeepPrep                & 94.37   & 92.65   & 91.92  & 94.67  & 93.51  & 92.93  & 93.76  & 92.17  & 92.04  \\
& Pipeline-Agent          & 95.16   & 93.43   & 92.44  & 93.49  & 94.97  & 92.17  & 95.06  & 93.31  & 94.76  \\
& Dataflow-Agent          & 95.84   & 94.82   & 93.94  & 93.58  & 95.86  & 93.04  & 96.78  & 95.83  & 95.28  \\ \hline\hline
\multicolumn{2}{l}{Forge-LLM (ours)}& 97.28   & 96.85   & 95.76  & 96.38  & 96.04  & 95.83  & 98.24  & 97.52  & 95.98  \\ 
\multicolumn{2}{l}{Relative Improvments}      & \textcolor{green!70!black}{+1.5\%}  & \textcolor{green!70!black}{+2.14\%}  & \textcolor{green!70!black}{+1.94\%} & \textcolor{green!70!black}{+1.81\%} & \textcolor{green!70!black}{+0.19\%} & \textcolor{green!70!black}{+3.00\%} & \textcolor{green!70!black}{+1.51\%} & \textcolor{green!70!black}{+1.76\%} & \textcolor{green!70!black}{+0.73\%} \\ \bottomrule

\end{tabularx}
\end{spacing}
\end{table*}

To answer RQ1, we compare Forge-LLM with representative prompting methods, agent frameworks, and preparation systems on the proposed benchmark. Table~\ref{overall_performance} reports the experimental results.

\noindent\textbf{Overall Performance.} Forge-LLM consistently achieves the best performance across all datasets and evaluation metrics, demonstrating its effectiveness in assembling executable log preparation pipelines. Compared with the strongest baseline, it improves performance by 0.19\%-3.00\%, with the largest gain achieved on CERT in terms of OE (+3.00\%). These results verify the overall superiority of the proposed framework.

\noindent\textbf{Dataset Complexity.} The results indicate that CERT is the most challenging benchmark, where all baselines exhibit the largest performance degradation (e.g., Direct-LLM achieves only 76.67 OE). This is because CERT requires integrating heterogeneous behavioral logs while preserving cross-source entity consistency. In contrast, LANL mainly involves structured security audit logs, whereas LogPub focuses on parsing and normalization over fixed log formats, making it comparatively easier.

\noindent\textbf{Architecture Contribution.} Performance improves consistently from prompting methods to agent frameworks and preparation-oriented systems. Prompting methods are limited in workflow construction, while agent frameworks benefit from explicit planning and tool orchestration. Preparation systems further improve output quality through reusable preparation operators and structured execution. By combining these capabilities within a unified framework, Forge-LLM consistently outperforms all baselines.

\noindent\textbf{Metric Analysis.} Different metrics exhibit different levels of difficulty. PIS generally achieves the highest scores, suggesting that modern LLMs can effectively understand preparation requirements, whereas OE remains the most challenging because it requires correct workflow execution and reference-equivalent outputs. Forge-LLM achieves the highest OE on all three benchmarks (95.76, 95.83, and 95.98), demonstrating its ability to generate high-fidelity preparation results.

\subsection{Entity grounding robustness}

\begin{table}[t]
\centering
\caption{Entity grounding performance under different cross-source identity uncertainty scenarios. NMI, ARI, and Purity evaluate the agreement between recovered behavioral clusters and ground-truth user groups, with Purity measuring the fraction of correctly assigned samples within each cluster.}
\label{tab:entity_grounding}
\renewcommand{\arraystretch}{1.1}
\begin{tabular}{llccc}
\toprule
\textbf{Category} & \textbf{Scenario} & \textbf{NMI} & \textbf{ARI} & \textbf{Purity} \\ \hline

\multirow{2}{*}{\begin{tabular}[c]{@{}l@{}}Identity \\ absence\end{tabular}} 
& Host anchor & 0.914 & 0.815 & 0.918 \\
& Email anchor & 0.878 & 0.679 & 0.918 \\ \hline

\multirow{4}{*}{\begin{tabular}[c]{@{}l@{}}Entity \\ relationship \\ ambiguity\end{tabular}} 
& Multi-host user & 0.912 & 0.804 & 0.925 \\
& Email alias & 0.873 & 0.659 & 0.918 \\
& Shared mailbox & 0.873 & 0.664 & 0.906 \\
& Shared kiosk & 0.892 & 0.650 & 0.875 \\ \hline

\multirow{2}{*}{\begin{tabular}[c]{@{}l@{}}Identifier \\ inconsistency\end{tabular}} 
& Host variation & 0.914 & 0.815 & 0.918 \\
& Email variation & 0.878 & 0.679 & 0.918 \\ \hline

\begin{tabular}[c]{@{}l@{}}Adversarial \\ corruption\end{tabular} 
& Host forgery & 0.892 & 0.529 & 0.853 \\ \hline\hline

\multicolumn{2}{c}{\textbf{Full identity}} & 1.000 & 1.000 & 1.000 \\ \bottomrule

\end{tabular}
\end{table}

To answer RQ2, we evaluate whether Forge-LLM can preserve entity-grounded behavioral continuity under cross-source identity uncertainty. Since entity grounding aims to associate heterogeneous log events generated by the same user into a unified behavioral group, we measure its effectiveness by evaluating the consistency between recovered entity-level clusters and the original user-level behavior groups. Specifically, we construct identity perturbation scenarios on the CERT r4.2 dataset by modifying identity-related attributes while preserving original user identities as ground truth. We consider four types of identity uncertainties: identity availability degradation, entity relationship ambiguity, identifier inconsistency, and adversarial identity corruption. We select the top-200 active users and collect 1,306,908 cross-source events from logon, file, device, and email logs. The recovered behavioral clusters are compared with ground-truth user groups using NMI, ARI, and Purity~\cite{DBLP:journals/jbd/LamariS17}, with results shown in Table~\ref{tab:entity_grounding}.

\noindent\textbf{Identity absence.}
This category evaluates entity grounding when explicit user identifiers are unavailable. Specifically, the host anchor scenario removes user IDs while retaining host information, whereas the email anchor scenario removes host identifiers and relies on communication identities. Forge-LLM achieves NMI/ARI scores of 0.914/0.815 and 0.878/0.679 in these two scenarios, respectively, demonstrating that heterogeneous identity evidence can effectively support cross-source behavior association even without direct user identifiers.

\noindent\textbf{Entity relationship ambiguity.}
This category evaluates cases where the mapping between identifiers and entities is no longer one-to-one. The multi-host user scenario simulates users operating multiple devices, while the email alias scenario introduces multiple identifiers for the same user. Forge-LLM maintains strong performance in both cases (NMI 0.912 and 0.873), showing its ability to consolidate fragmented behaviors. In contrast, shared mailbox and shared kiosk scenarios introduce multiple users under the same identifier, causing larger degradation due to entity collisions, especially in Purity.

\noindent\textbf{Identifier inconsistency.}
This category evaluates representation-level variations of the same identity, including hostname variation and email variation. After normalization, both scenarios achieve performance comparable to their corresponding anchor-based settings, indicating that superficial identifier inconsistencies can be effectively mitigated without affecting entity grounding.

\noindent\textbf{Adversarial corruption.}
This category evaluates targeted identity manipulation, where malicious events are assigned fabricated host identifiers. Although this scenario leads to the largest degradation (ARI 0.529 and Purity 0.853), Forge-LLM still significantly outperforms the random baseline, demonstrating its capability to exploit behavioral context beyond individual identity attributes.

% Overall, these results demonstrate that Forge-LLM can robustly organize cross-source logs around persistent entities under incomplete, inconsistent, and corrupted identity information, thereby preserving behavioral continuity for downstream insider threat analysis.

\subsection{Robustness under execution perturbation.}

\begin{figure*}[t]
	\centering
	\begin{subfigure}[t]{0.32\textwidth}
		\includegraphics[width=\textwidth]{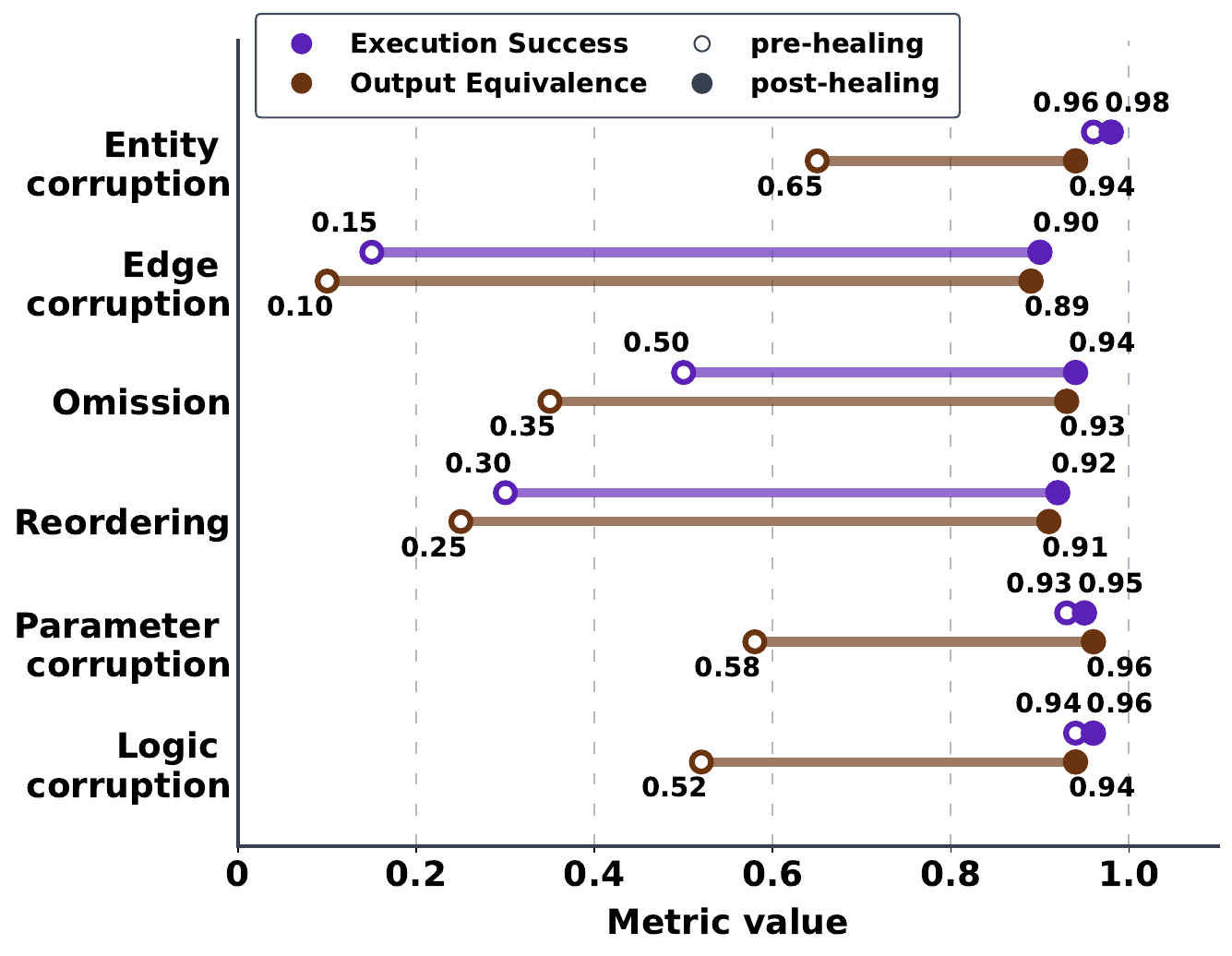}
		% \vspace*{-1.5\baselineskip}
		\caption{Recovery performance on LogPub.}
		\label{Performance:CERTr4.2}
	\end{subfigure}
	\begin{subfigure}[t]{0.32\textwidth}
		\includegraphics[width=\textwidth]{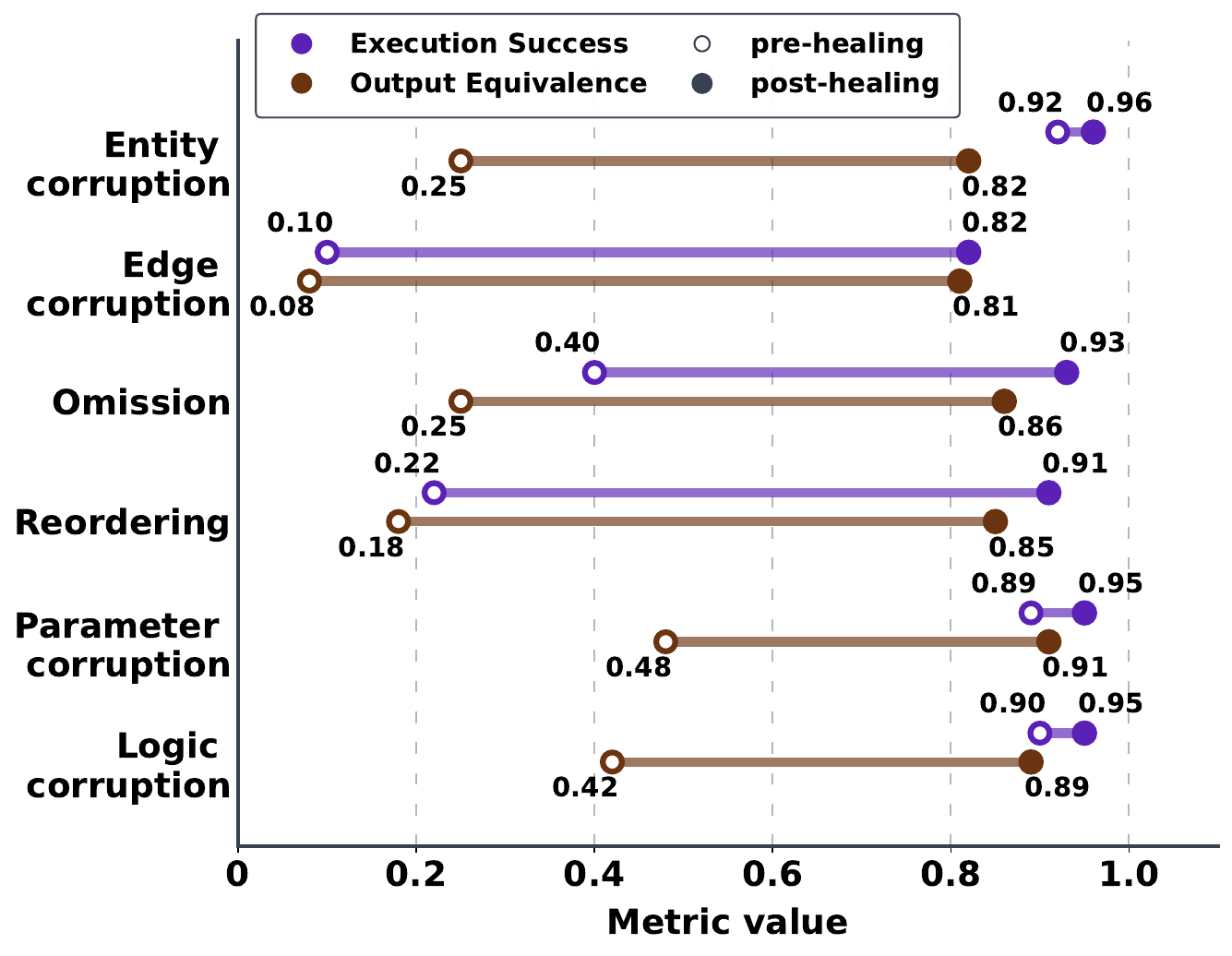}
		% \vspace*{-1.5\baselineskip}
		\caption{Recovery performance on CERT.}
		\label{Performance:CERTr5.2}
	\end{subfigure}  
	\begin{subfigure}[t]{0.32\textwidth}
		\includegraphics[width=\textwidth]{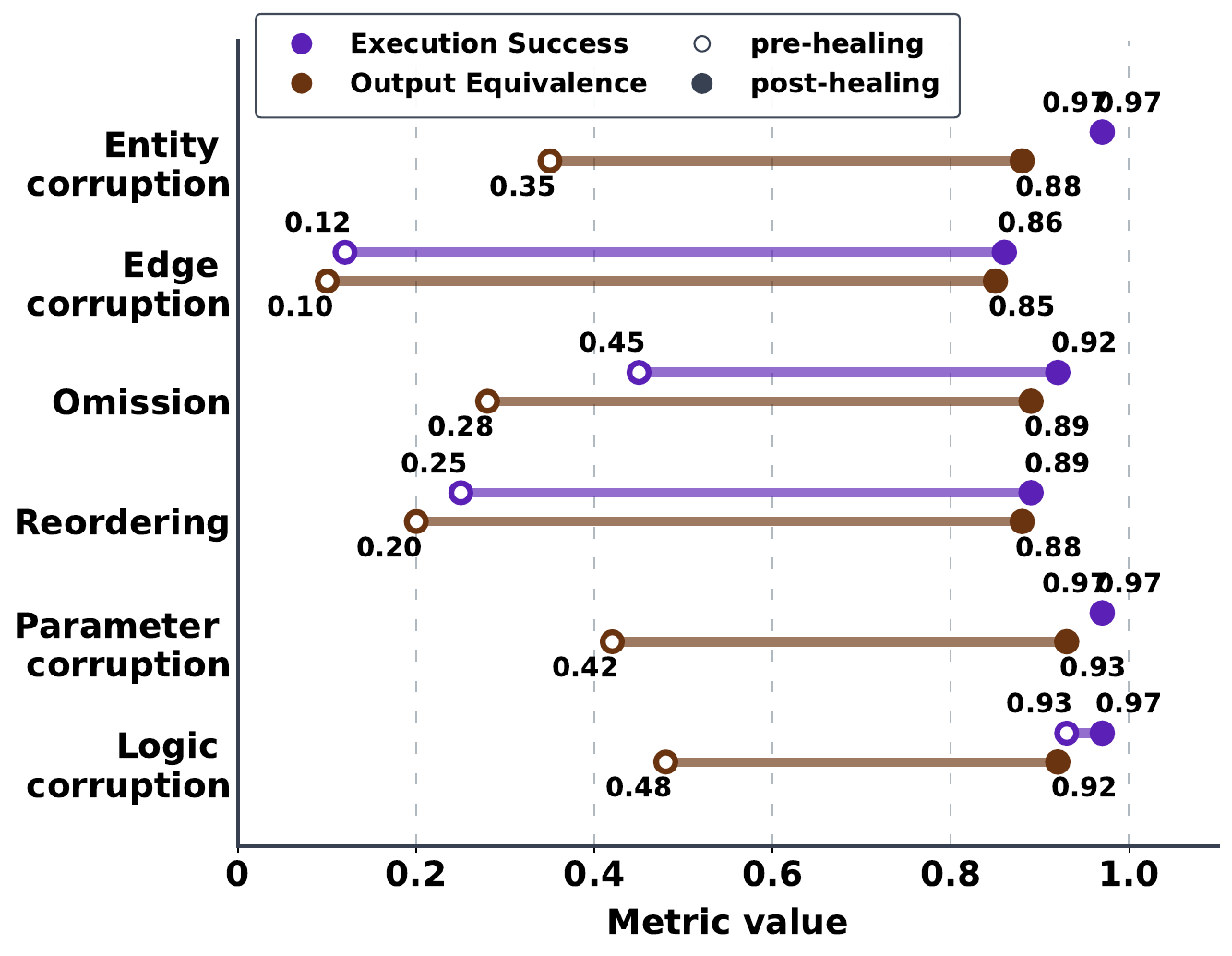}
		% \vspace*{-1.5\baselineskip}
		\caption{Recovery performance on LANL.}
		\label{Performance:PicoDomain}
	\end{subfigure}  
	\caption{Runtime self-stabilization evaluation of Forge-LLM under six execution perturbations across three datasets.}
	\label{emb:EMB}
	% \vspace*{-1em}
	\label{faliure_recovery}
\end{figure*}

To answer RQ3, we evaluate the runtime self-stabilization capability of Forge-LLM by injecting execution perturbations into the generated execution graphs. Specifically, we introduce six representative perturbation types to simulate potential execution inconsistencies:
\begin{itemize}[nosep, leftmargin=*]
    \item Logic corruption: modifies operator logic and introduces semantic deviations;
    \item Parameter corruption: changes operator configurations and affects execution behaviors;
    \item Reordering: alters operator execution sequences and violates dependency constraints;
    \item Omission: removes critical operators from the execution graph;
    \item Edge corruption: modifies graph dependencies and disrupts data flow relationships;
    \item Entity corruption: breaks entity associations across heterogeneous logs.
\end{itemize}
These perturbations cover operator-level, graph-level, and semantic-level failures, providing a comprehensive evaluation of Forge-LLM's runtime self-stabilization capability.

We measure the recovery performance using \textit{Execution Success} (ES) and \textit{Output Equivalence} (OE) before and after self-repair. ES evaluates whether the execution graph can complete successfully without runtime failures, while OE measures the consistency between recovered outputs and original results. The overall results are presented in Fig.~\ref{faliure_recovery}. Across three datasets, Forge-LLM consistently improves both execution reliability and output correctness after runtime stabilization. LogPUB achieves the best recovery performance, followed by LANL and CERT, due to the increasing complexity of log preparation scenarios. Specifically, LANL contains diverse enterprise audit behaviors, while CERT involves more complex user-centric activity dependencies, making entity alignment and execution recovery more challenging. Nevertheless, Forge-LLM maintains robust recovery capability across all datasets.

Different perturbations exhibit distinct impacts on execution stability. For operator-level perturbations, including \textit{Logic corruption} and \textit{Parameter corruption}, ES remains high before repair (above 0.89), while OE decreases to 0.42--0.58 due to hidden semantic inconsistencies. After self-repair, Forge-LLM restores OE to 0.89--0.96 by identifying execution deviations and applying recovery strategies.

For graph-level perturbations, including \textit{Reordering}, \textit{Omission}, and \textit{Edge corruption}, execution dependencies are directly disrupted, resulting in more severe degradation. Edge corruption has the largest impact, reducing ES and OE to 0.10 and 0.08 on CERT, respectively. After stabilization, Forge-LLM recovers ES to 0.82--0.94 and OE to 0.81--0.93 across datasets, demonstrating its ability to repair disrupted execution dependencies. For \textit{Entity corruption}, although ES remains high, OE decreases significantly due to broken entity associations, reaching 0.25 on CERT. Through entity-aware validation and recovery, Forge-LLM improves OE to 0.82, preserving semantic consistency across heterogeneous logs.

Overall, Forge-LLM effectively addresses the limitations of post-hoc failure diagnosis and cascading error propagation in existing LLM-based data preparation systems. By continuously monitoring execution inconsistencies, retrieving suitable mitigation strategies from the recovery strategy pool, and performing runtime self-repair, Forge-LLM corrects intermediate failures before they propagate to downstream stages, thereby resolving Challenge 3 and enabling reliable log preparation under evolving environments.

\subsection{Scalability Analysis of Forge-LLM}

\begin{figure*}[t]
	\centering
	\begin{subfigure}[t]{0.32\textwidth}
		\includegraphics[width=\textwidth]{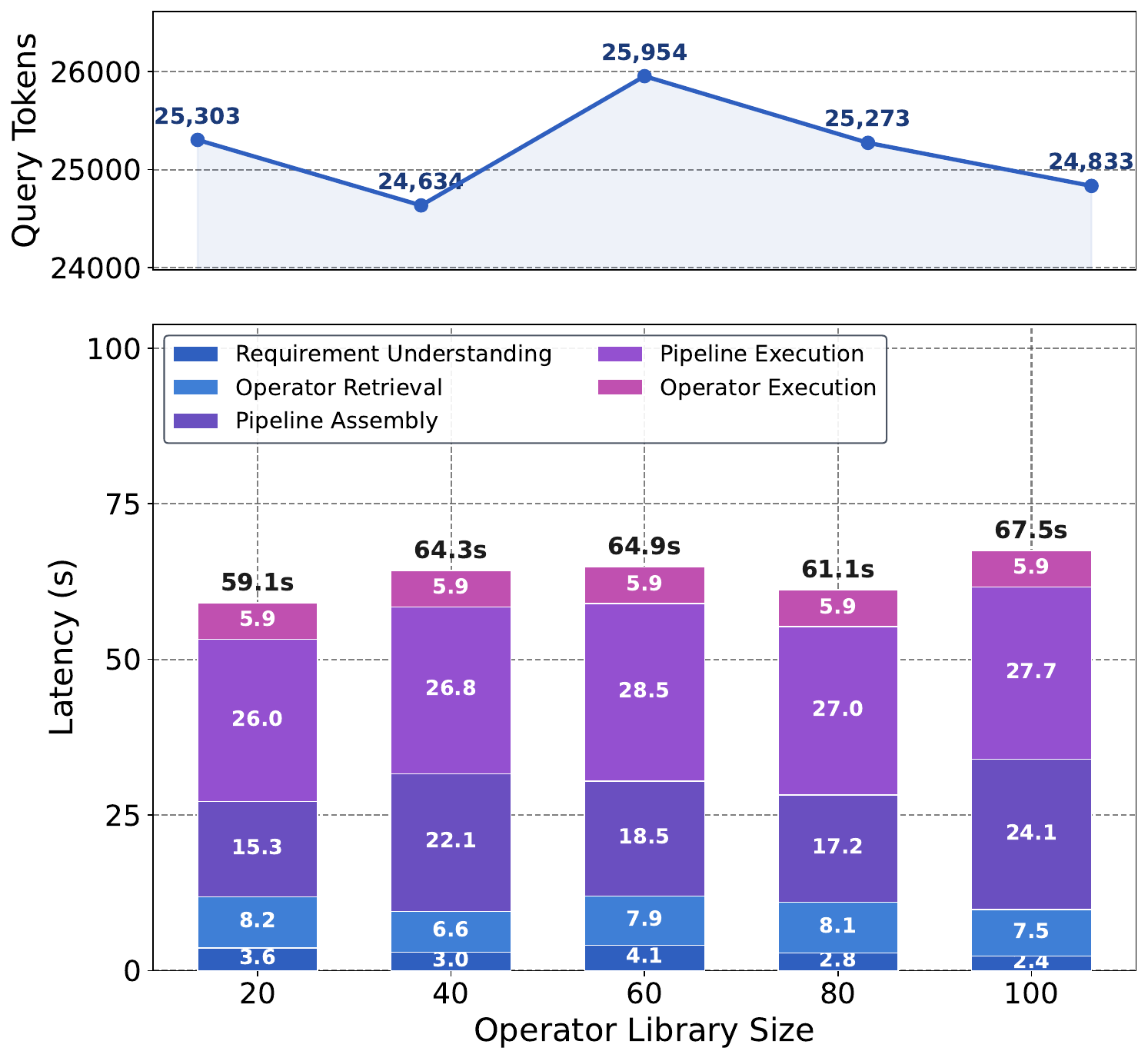}
		% \vspace*{-1.5\baselineskip}
		\caption{Operator pool size scaling.}
		\label{Performance:CERTr4.2}
	\end{subfigure}
	\begin{subfigure}[t]{0.32\textwidth}
		\includegraphics[width=\textwidth]{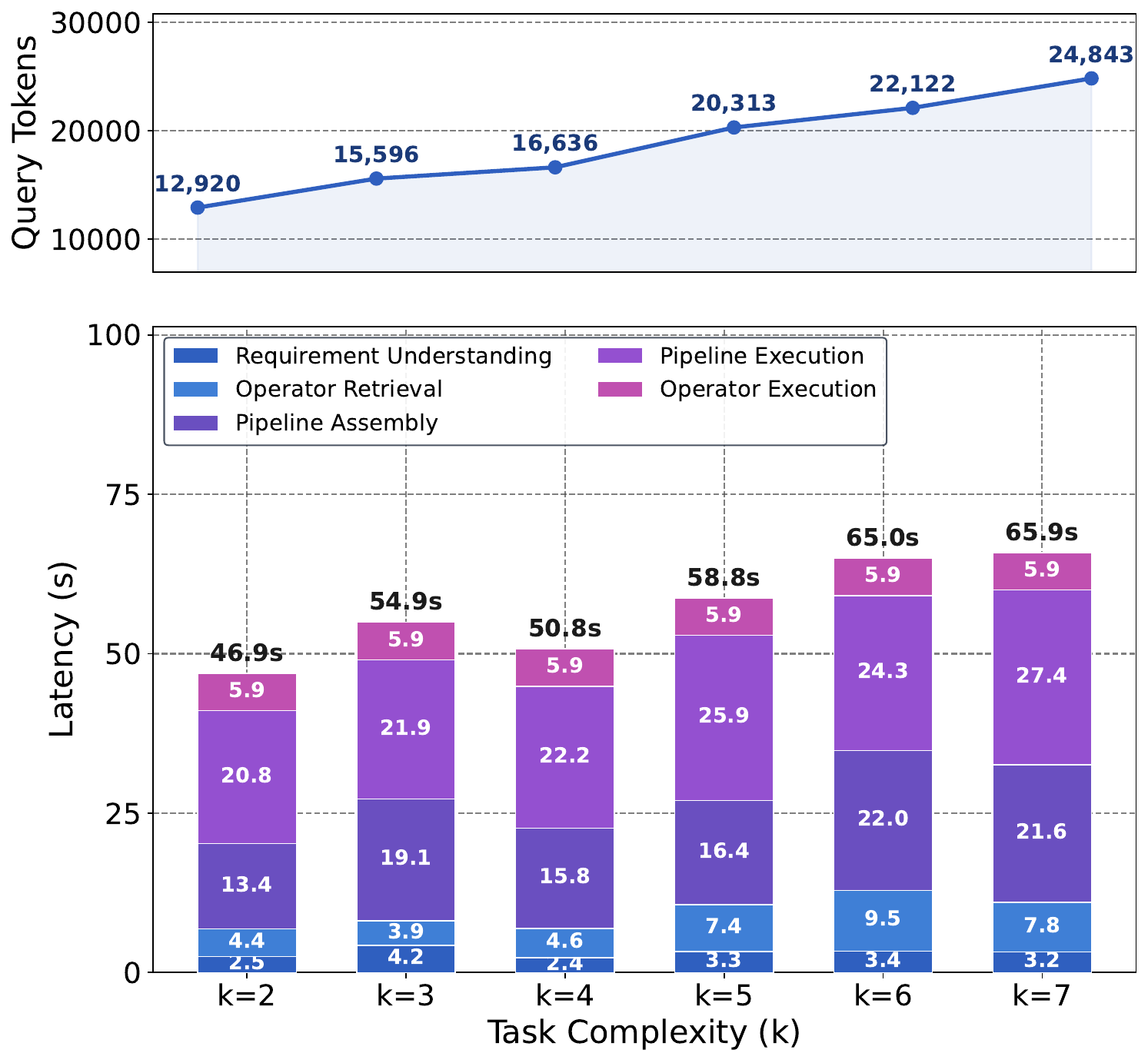}
		% \vspace*{-1.5\baselineskip}
		\caption{Task complexity scaling.}
		\label{Performance:CERTr5.2}
	\end{subfigure}  
	\begin{subfigure}[t]{0.32\textwidth}
		\includegraphics[width=\textwidth]{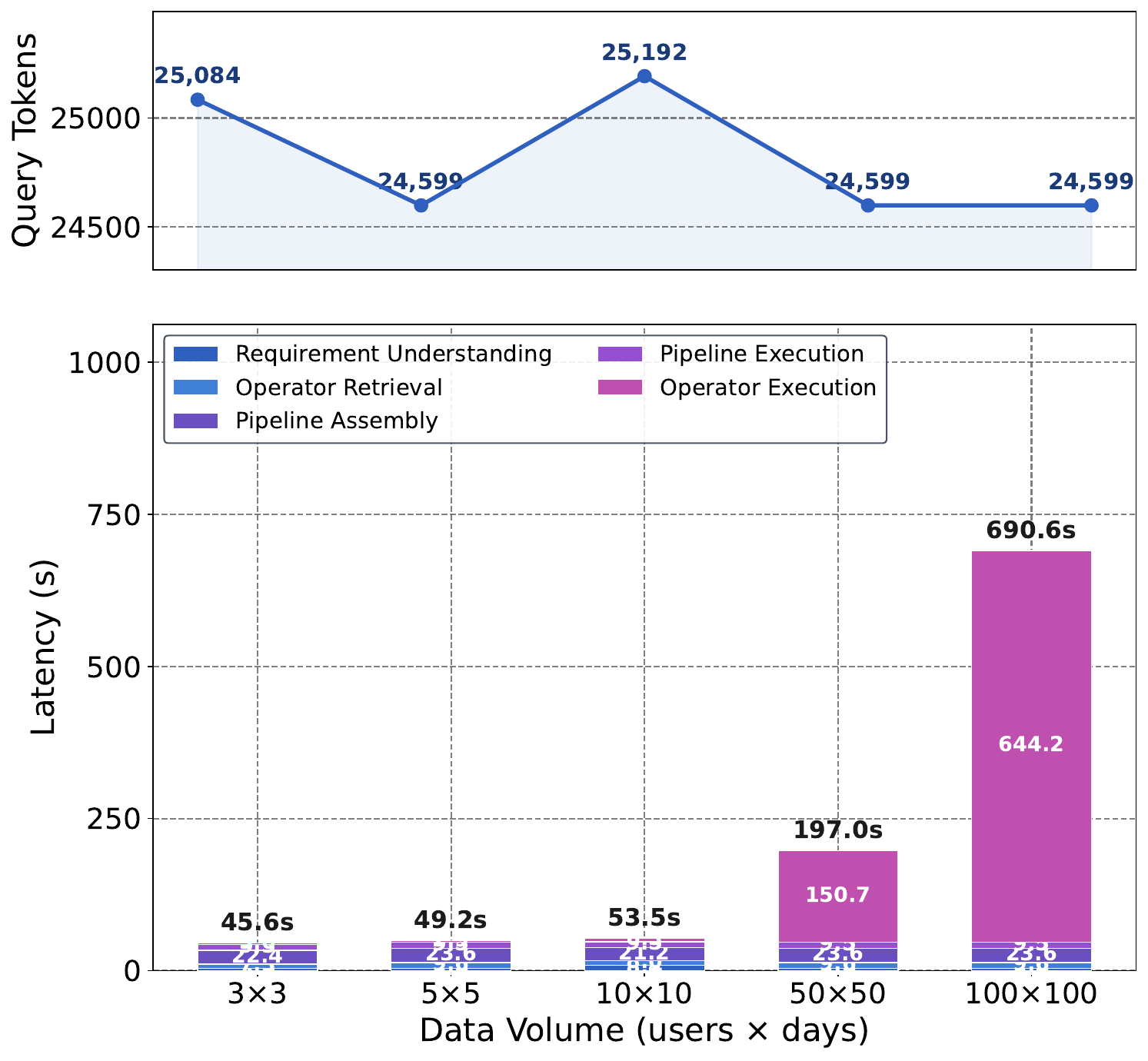}
		% \vspace*{-1.5\baselineskip}
		\caption{Data volume scaling.}
		\label{Performance:PicoDomain}
	\end{subfigure}  
	\caption{Scalability analysis of Forge-LLM under varying workload configurations, including operator pool size, data volume, and task complexity.}
	\label{emb:EMB}
	% \vspace*{-1em}
	\label{fig:cost_scalability}
\end{figure*}

To answer RQ4, we evaluate the scalability of Forge-LLM from three complementary perspectives, including operator pool size, data volume, and task complexity. Specifically, we progressively enlarge the standard operator pool while fixing the workload, increase the amount of processed log data under an identical execution graph, and construct tasks with increasing execution graph complexity while keeping the dataset and operator pool unchanged. For each setting, we measure the latency of five execution stages, namely Requirement Understanding, Operator Retrieval, Pipeline Assembly, Pipeline Execution, and Operator Execution, together with the overall token consumption. The results are illustrated in Fig.~\ref{fig:cost_scalability}.

\textbf{Impact of operator pool size.}
As the operator pool expands from 20 to 100 operators, Forge-LLM maintains stable response latency and token consumption. Although a larger operator pool introduces additional retrieval candidates, the operator retrieval overhead remains nearly unchanged, while other stages exhibit only minor fluctuations. This demonstrates that the proposed operator indexing and retrieval mechanism can effectively support the expansion of reusable operators without introducing significant reasoning overhead.

\textbf{Impact of data volume.}
When increasing the log volume from 1,946 to 860,169 events, the latency of LLM-driven stages remains nearly constant, while the additional execution cost mainly comes from operator execution. Meanwhile, token consumption remains stable across different data scales, indicating that Forge-LLM separates execution workload growth from LLM-based planning overhead and can maintain efficient orchestration for large-scale log processing.

\textbf{Impact of task complexity.}
As task complexity increases from $k=2$ to $k=7$, both response latency and token consumption exhibit a gradual increase. This growth mainly results from the increased reasoning requirements for execution graph synthesis, including additional operator selection and dependency construction. Nevertheless, the overall cost grows smoothly with task complexity, indicating that the LLM-based planning process introduces predictable overhead when generating more complex execution graphs.

Overall, the results show that Forge-LLM exhibits robust scalability across different workload configurations. The framework maintains stable LLM reasoning overhead while adapting to larger operator repositories, increasing data volumes, and more complex execution requirements.

\subsection{Evaluation on Downstream Tasks}

\begin{figure}[t]
	\centerline{\includegraphics[width=0.9\columnwidth]{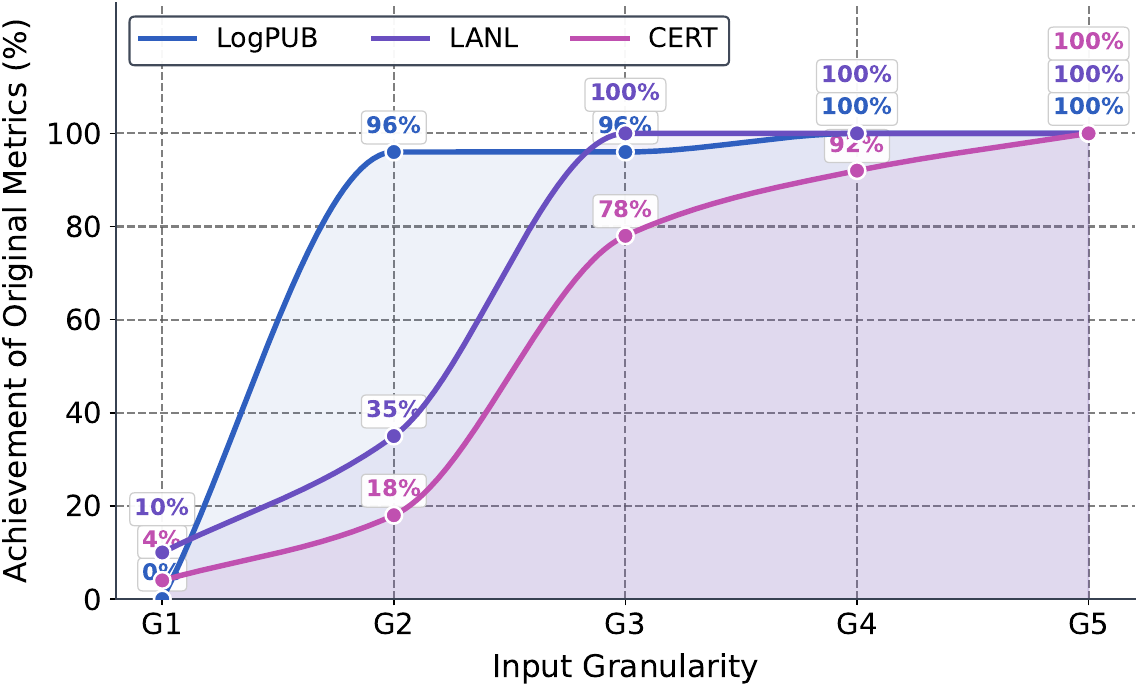}}
	\caption{Downstream performance retention of Forge-LLM generated datasets under different specification granularities.}
	\label{granularity}
\end{figure}

To answer RQ5, we evaluate the effectiveness of Forge-LLM-generated preprocessing pipelines on downstream tasks under different levels of user-provided requirements. Specifically, we select three representative datasets, including LogPub, LANL, and CERT, and construct five levels of natural language specifications (G1-G5) with gradually increasing granularity, ranging from coarse-grained objectives to fine-grained execution descriptions. Specifically, 
G1 only provides the preprocessing goal; 
G2 specifies the target task and major processing stages; 
G3 introduces the key methods and processing objects; 
G4 describes operator-level procedures; 
and G5 further includes detailed operations and output constraints. 
Given each specification, Forge-LLM generates the corresponding preprocessing pipeline and prepared dataset, which are evaluated using the same downstream models as the original studies. The F1-score reported with expert-designed preprocessing scripts is treated as the reference performance (100\%), and the relative performance achieved by Forge-LLM-generated datasets is presented in Fig.~\ref{granularity}.

On LogPub, we select DeepLog~\cite{DBLP:conf/ccs/Du0ZS17} as the representative sequence-based anomaly detection method. Since the preprocessing mainly involves log parsing and session sequence construction, coarse-grained specifications are sufficient to generate effective pipelines. Forge-LLM achieves 96\% of the expert performance with G2 and G3 specifications and reaches approximately 100\% with G4 and G5, indicating that sequence-oriented tasks can be synthesized with limited semantic constraints.

On LANL, we evaluate Forge-LLM with LMTracker~\cite{DBLP:journals/ijon/FangWFH22}, a representative graph-based lateral movement detection method. Compared with LogPub, LANL requires explicit modeling of entities and relationships, including authentication filtering, heterogeneous graph construction, and metapath extraction. The generated dataset achieves only 10\% and 35\% of expert performance under G1 and G2, while G3 improves the performance to 100\% by introducing key preprocessing methods and graph structures.

On CERT, we select ITDLM~\cite{DBLP:conf/coling/SongZG25} as the representative LLM-based insider threat detection method. Due to the involvement of heterogeneous log integration, semantic normalization, entity-aware aggregation, and behavior representation, CERT requires more detailed specifications. Forge-LLM achieves 4\%, 18\%, 78\%, and 92\% of expert performance from G1 to G4, respectively, and reaches 100\% under G5 with detailed execution constraints and output requirements.

Overall, the results demonstrate that the required specification granularity depends on preprocessing complexity. Simple sequence-based tasks can be effectively addressed with high-level requirements, while complex security analytics tasks require finer-grained descriptions to capture domain-specific semantics. Nevertheless, Forge-LLM can consistently translate natural language specifications into effective preprocessing pipelines and achieve expert-level downstream performance with appropriate requirement granularity.

\bibliographystyle{IEEEtran}
\bibliography{Forge-LLM}

\end{document}